\documentclass[11pt]{article}
\usepackage[margin=1.05in]{geometry}
\usepackage[T1]{fontenc}
\usepackage{amsmath}
\usepackage{booktabs}
\usepackage{caption}
\usepackage{graphicx}
\usepackage[numbers,sort&compress]{natbib}
\usepackage{microtype}
\usepackage{setspace}
\usepackage{xcolor}
\usepackage{xurl}
\usepackage{hyperref}
\hypersetup{colorlinks=true,linkcolor=black,citecolor=[rgb]{0,0.35,0.65},urlcolor=[rgb]{0,0.35,0.65}}
\title{\vspace{-3.2em}The Missing First Rung:\\
Young Workers in AI-Exposed Occupations\\ Before and After ChatGPT}
\author{Leonardo Camacho Pel\'{a}ez\\ {\normalsize Independent researcher}}
\date{December 2026}

\begin{document}
\maketitle

\begin{abstract}
In the occupations where AI is now used most, the number of workers aged 20--24 for every worker aged 35--44 is a fifth lower than it was in 2014--19. In occupations with no measured AI use, it is 6\% lower. Using public data on 294 occupations from 2014 to 2025, I ask who fell behind, and when. Only one age group shows a clear loss. Employment of workers aged 20--24 fell further where AI exposure is higher; at ages 25--34, 35--44 and 45--54 I find no clear pattern. But much of the fall, by most measures more than half, came early. The ratio in exposed occupations was already 15\% below normal in 2022, a year that ended one month after ChatGPT was released. A chart that begins in 2022 misses this. The gap between exposed and unexposed occupations was at its widest in 2025, though its growth since 2022 is not yet distinguishable from noise. The data cannot say whether AI, remote work or something else is the cause. I set out which 2026 figures would count as evidence, though weak evidence, that the gap is widening or closing.
\end{abstract}

\section{Introduction}

In the years before the pandemic, the United States employed about as many customer service representatives aged 20--24 as aged 35--44: 394,000 and 406,000 on average between 2014 and 2019. By 2025 the younger group stood at 356,000, after swinging between 381,000 and 442,000 in the three years before, while the older had grown to 513,000.

Customer service is also one of the occupations in which people now use AI most. If AI lets experienced people do what beginners were once hired to do, we should expect fewer beginners, even without layoffs. The first rung of the ladder would go missing. That would matter beyond the jobs themselves, because routine work is how beginners become experts. If firms stop hiring them, they may later run short of experienced workers.

This paper follows 294 occupations through twelve years of public data, sorts them by how much their tasks are already done with AI, and asks two questions.

\begin{figure}[t]
\centering
\includegraphics[width=0.86\linewidth]{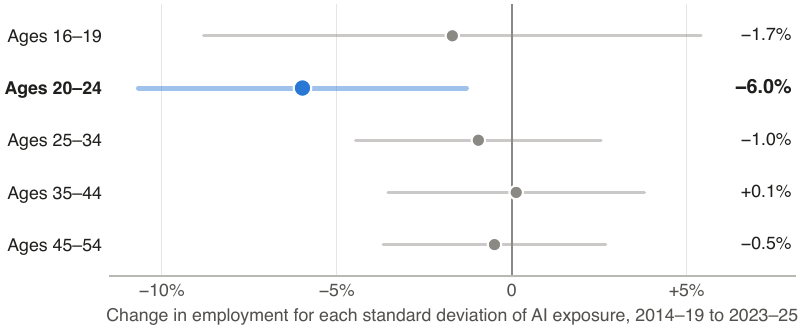}
\caption{\textbf{Only workers in their early twenties clearly lost ground.} The change in employment that goes with each additional standard deviation of AI exposure, by age, comparing 2023--25 with 2014--19 across 294 occupations. Lines show 95\% intervals. Percentages are log points $\times$ 100.}
\label{fig:age}
\end{figure}

\textbf{Who fell behind?} Workers in their early twenties. Where AI exposure is higher, employment at ages 20--24 has fallen further since 2014--19. At ages 25--34, 35--44 and 45--54 I find no such pattern (Figure~\ref{fig:age}).

\textbf{When?} Largely before generative AI was in wide use. In the most exposed fifth of occupations, the ratio of workers aged 20--24 to workers aged 35--44 stood 20\% below its 2014--19 average in 2025. It was already 15\% below in 2022 (Figure~\ref{fig:long}). ChatGPT was released in the last weeks of that year. Any account that starts the clock in 2022 starts from a level that was already unusually low.

These two facts pull in different directions. The first looks like what AI should do to beginners. The second suggests that the decline began before AI could have been the main cause. The useful question is therefore whether the gap is still growing, and here the data through 2025 are not decisive. Section~\ref{sec:next} says what the 2026 figures would have to show.

\textbf{Related evidence.} That young workers are losing ground in exposed occupations is by now well documented. In payroll records, employment of 22--25-year-olds in exposed jobs is 19\% below where it would be had it kept pace with less-exposed peers, mostly through reduced hiring~\citep{brynjolfsson_chandar_chen2025}. R\'esum\'e data show junior employment falling at firms that adopt AI~\citep{hosseini_lichtinger2026}. In the Current Population Survey (CPS), the share of 20--24-year-olds in the most exposed occupations has declined through weaker entry~\citep{atkinson_yamco2026}, and \citet{bhardwaj2026young} finds a 9\% fall for ages 22--25 relative to ages 35--49, concentrated in the most recent months.

The timing is disputed. \citet{orr_tucker_warren2026} find that outcomes for graduates in the most exposed majors diverged immediately after ChatGPT's release. \citet{dominski_boes_lee2026} find a fall in under-30 employment where exposure rose more, and no such pattern between 2017 and 2022. In the payroll records, exposed occupations were still close to their 2018--19 relative position in late 2022~\citep{brynjolfsson_chandar_chen2025}. On the other side, \citet{frank2026} show that conditions in AI-exposed jobs were deteriorating before ChatGPT, \citet{bhardwaj2026young} notes that a 2022 baseline was already below most of 2015--19, and \citet{meng_chen2026} show that earlier recessions and their aftermaths produced similar declines. These studies differ in data, age groups and measures of exposure. What I add is a longer run of one simple ratio, from public tables that anyone can update.

The cause is disputed as well. In two studies that set remote work against AI exposure, remote work explains more of the weakness in early careers~\citep{lambert_schindler2026,tedeschi2026}; in a third, at least half of the decline survives controls for remote work~\citep{dominski_boes_lee2026}. \citet{fairlie_wu2026} see no significant relative rise in unemployment among recent graduates by the summer of 2026, \citet{humlum_vestergaard2025} find precisely estimated null effects on earnings and hours in Denmark, and Anthropic's latest report finds no visible effect of AI on unemployment or pay, and judges it unclear how much of the weakness among young, exposed graduates is due to AI~\citep{anthropic2026undercurrents}.

\section{Data and Measure}

\textbf{The ratio.} For a group of occupations $q$ in year $t$,
\begin{equation}
R_{qt} = \frac{\text{workers aged 20--24 in } q}{\text{workers aged 35--44 in } q}.
\end{equation}
The younger band is the narrowest in the public tables that captures entry into adult careers. The older band is established but not near retirement. A falling ratio means that an occupation is tilting away from beginners. It does not say why: fewer may be hired, more may leave, or the older group may simply grow.

\textbf{Employment.} The Bureau of Labor Statistics (BLS) publishes annual average employment by detailed occupation and age~\citep{bls_cps}. I match 397 occupations with complete data for 2020--2025 to the exposure index by title. They hold about 70\% of national employment between ages 20 and 54.\footnote{The 2025 averages rest on eleven months, because no October survey was published.}

The long view needs occupations that can be followed back to 2014. In 2020 the CPS adopted a new list of occupations, and some categories absorbed others. ``Computer occupations, all other'' grew from 47,000 workers aged 20--54 to 652,000 in a single year, on paper. I keep the 318 occupations with unbroken series and drop 24 whose recorded employment more than doubled or halved between 2019 and 2020. The remaining 294 form the main sample, with 78\% of the matched workforce in 2025. The losses include software developers and general secretaries, two of the largest exposed occupations.

\textbf{Exposure.} The index combines what language models can do with what people use Claude to do at work, giving more weight to uses that automate a task~\citep{massenkoffmccrory2026labor}. I use the version released on 15 December 2026, which improves the match between Claude usage and occupations~\citep{anthropic_economic_index}.\footnote{With the March 2026 version, used in the preprint, the main estimate for 2023--25 in Table~\ref{tab:main} is $-0.051$ instead of $-0.061$, and the exposed ratio in 2022 and 2025 is 14\% and 20\% below its old average instead of 15\% and 20\%.} It is built from usage in August and November 2025. It therefore identifies the occupations where AI is used \emph{now}; it does not record when AI arrived. Earlier changes in these jobs may themselves have shaped who uses AI in them.

I compare two groups. The first is the most exposed fifth of the 397 occupations (an index of about 0.20 or more; 57 of them are in the main sample), such as customer service representatives, accountants, office clerks and financial managers. The second is the occupations with an index of exactly zero, such as carpenters, waiters and stock handlers: 184 of the 397, and 130 of the main sample. Zero means too little use of Claude to measure, not that nobody in the job uses AI.\footnote{The preprint split occupations into five equal groups. Because 195 occupations tied at zero in the March index, the split between the lowest groups was arbitrary: it followed the order of occupation codes. The preprint's finding that young workers \emph{gained} ground in the least-exposed fifth (a ratio rising from 0.630 to 0.684 between 2022 and 2025) was a product of that split. With all zero-exposure occupations together, the ratio was flat, at 0.621 and 0.619. This version replaces that comparison.}

\section{Who Fell Behind}
\label{sec:who}

To use all 294 occupations and not only the two ends, I compare each occupation with its own past:
\begin{equation}
y_{ot} = \alpha_o + \delta_t + \sum_{p}\beta_p\,(A_o \times \mathbf{1}[t\in p]) + \varepsilon_{ot}.
\label{eq:main}
\end{equation}
Here $A_o$ is the exposure of occupation $o$ in standard deviations; one standard deviation is 0.16 on the index, and the two groups differ by about 2.4. The outcome $y_{ot}$ is either the log of employment at a given age or the log of the ratio of young to mid-career workers, with 0.5 (thousand) added to each count so that small cells can be kept. The periods $p$ are 2020--21, 2022 and 2023--25, each measured against 2014--19. Occupations are weighted by their 2020 employment, and standard errors are clustered by occupation.

\textbf{One age group stands out.} Figure~\ref{fig:age} estimates this separately for five age bands. At ages 20--24, each standard deviation of exposure goes with employment 6.0\% lower in 2023--25 (standard error 2.4). At ages 25--34, 35--44 and 45--54, the estimates lie between $-1.0\%$ and $+0.1\%$. The fall at 20--24 differs significantly from each of those three bands. The estimate for teenagers is too imprecise for a clear answer: the difference between them and the 20--24 group falls just short of significance ($p=0.06$). The result for ages 20--24 is less firm when every occupation counts equally ($-6.0\%$, standard error 3.3), and too imprecise to judge within broad occupational families ($-3.4\%$, 5.0).

This matters for the ratio, which could also fall because the older group grew. In raw numbers it did: by 2025 the most exposed occupations employed 12\% fewer 20--24-year-olds than in 2014--19, and 9\% more 35--44-year-olds. But the number of Americans aged 35--44 grew by 13\% over the same period, and the number aged 20--24 by only 2\%. Per head of population, mid-career employment in these occupations was 3\% lower than before, and young employment 14\% lower. The loss is among workers in their early twenties, not in mid-career. Teenage employment in these occupations rose by 13\%.

\textbf{It is not just technology.} Table~\ref{tab:main} gives the same test for the ratio. By 2023--25, each standard deviation of exposure goes with a ratio about 6\% lower. The obvious suspect is the end of the pandemic hiring boom in software, but removing every computer and mathematical occupation leaves the estimate slightly larger. Software developers, whose category was redefined in 2020, are already missing from the long sample, so this test removes less than it seems to. Still, most of the fall in young workers in the exposed group was in shops and offices.

\begin{table}[t]
\centering
\caption{\textbf{More-exposed occupations tilted further away from young workers.} Change in the log ratio of workers aged 20--24 to workers aged 35--44 for each standard deviation of exposure, relative to 2014--19. Standard errors in parentheses.}
\label{tab:main}
\small
\begin{tabular}{@{}lccc@{}}
\toprule
& 2020--21 & 2022 & 2023--25\\
\midrule
Main estimate & $-0.014$ & $-0.038$ & $\mathbf{-0.061}$\\
 & (0.015) & (0.019) & (0.014)\\
\addlinespace
Without computer and mathematical jobs & $-0.011$ & $-0.045$ & $-0.067$\\
 & (0.016) & (0.019) & (0.015)\\
Ages 25--34 instead of 20--24 & $\phantom{-}0.014$ & $\phantom{-}0.004$ & $-0.011$\\
 & (0.007) & (0.012) & (0.009)\\
Every occupation weighted equally & $-0.026$ & $-0.020$ & $-0.074$\\
 & (0.032) & (0.041) & (0.033)\\
Within occupational family and year & $\phantom{-}0.020$ & $-0.036$ & $-0.027$\\
 & (0.028) & (0.031) & (0.019)\\
\bottomrule
\end{tabular}
\end{table}

\section{When It Happened}

\begin{figure}[t]
\centering
\includegraphics[width=0.9\linewidth]{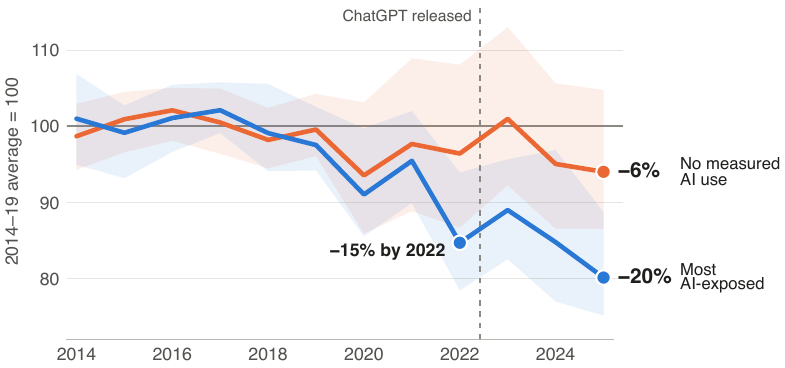}
\caption{\textbf{Much of the fall came before ChatGPT.} Workers aged 20--24 per worker aged 35--44, indexed to the 2014--19 average. Shading shows 95\% intervals from resampling occupations. Points are annual averages; the dashed line marks the end of November 2022.}
\label{fig:long}
\end{figure}

\textbf{Before the pandemic, the ratio was flat in both groups.} From 2014 to 2019 (Figure~\ref{fig:long}), neither group strayed more than 2.5\% from its average, and exposure predicted no trend in the ratio ($p=0.96$).

\textbf{By 2022, the exposed occupations had slipped.} The ratio fell in both groups in the pandemic year of 2020, and both partly recovered in 2021. In 2022 they appear to part. Occupations with no measured AI use stood 4\% below their old average; the most exposed stood 15\% below. The gap in that single year is only borderline significant (95\% interval: $-2$ to 25 points).

\textbf{Since then they have slipped further, but not clearly.} The ratio rose in both groups in 2023, then fell in both in 2024 and 2025. In exposed occupations it ended 20\% below its starting level (95\% interval: 11\% to 25\%). The gap between the two groups was 12 points in 2022 and 14 in 2025, when the interval, 2 to 25, only just excludes zero. In the regression, the estimate for 2023--25 measured against 2022 is $-0.023$ (standard error 0.018), and for 2025 alone it is $-0.038$ (0.019), right at the usual 5\% threshold. The long decline is clear in these data. A separate decline since ChatGPT is not, yet.

How much came first? On the raw ratio, 77\% of the 2025 fall was in place by 2022. The gap between the two groups gives 84\%, adjusting the ratio for the ageing of the population gives 57\%, and the regression, comparing 2022 with 2025, gives half. The exact share is uncertain: the 95\% interval around the 77\% runs from 43\% to more than 100\%. These measures all put half or more of the fall before generative AI was in wide use, but they all give large occupations more weight. When every occupation counts equally, the 2022 fall is small and imprecise (Section~\ref{sec:limits}).

The occupations between the two groups, with some AI use but less, ended 15\% below their old average. Their ratio was already sliding from 2015, so ``flat before the pandemic'' describes the two groups in Figure~\ref{fig:long}, not every occupation.

\section{What the Data Cannot Tell Us}
\label{sec:limits}

\textbf{Exposed occupations resemble each other.} They are mostly office, sales and administrative jobs, and anything else that struck those jobs looks like exposure here. When I compare occupations only with others in the same broad family, in the same year, the estimate falls to $-0.027$, with a 95\% interval from about $-0.065$ to $0.010$. The public data are too thin to say whether exposure matters \emph{within} families. This is the strongest reason for caution.

\textbf{Remote work is a serious rival.} Many of the same occupations moved home in 2020. New workers are harder to train at a distance, and the timing in Figure~\ref{fig:long} fits that explanation at least as well as it fits AI. I do not control for remote work.

\textbf{Large occupations set the timing.} When every occupation counts equally, however small, the 2022 decline is no longer visible, though the later one is. Retail salespeople matter most: they account for three-fifths of the fall in young workers in the exposed group. Without them that fall is 7\%, not 12\%, and the ratio is 16\% below its old level, not 20\%. The estimates in Table~\ref{tab:main} barely move, but the gap is more sensitive: without retail salespeople it averages 8 points in 2022--25, not 12. The thresholds in Section~\ref{sec:next} therefore apply only to the full sample.

\textbf{The ratio counts jobs, not hires.} It is an annual snapshot of who is employed. A slowdown in hiring appears in it late, and mixed with everything else that moves people between jobs.

\section{What to Look for Next}
\label{sec:next}

If the pandemic and its aftermath caused the decline, the gap should stop widening as they recede. If AI is now adding to it, the gap should keep growing. The next annual figures bear on this, so it is worth saying now how to read them.

\begin{figure}[t]
\centering
\includegraphics[width=0.9\linewidth]{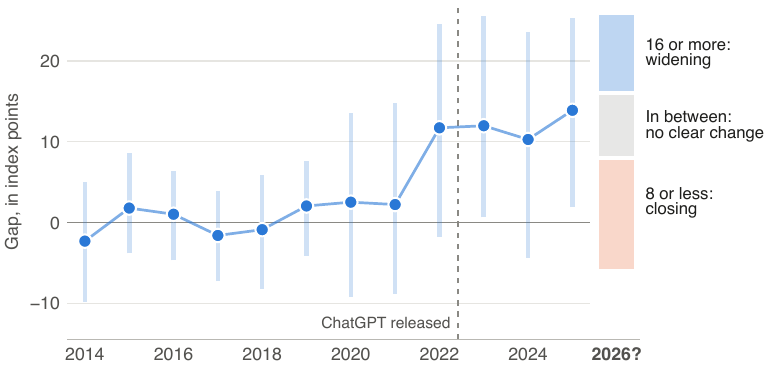}
\caption{\textbf{How to read 2026.} The gap between the two lines in Figure~\ref{fig:long}: how much further the ratio has fallen in the most exposed occupations than in those with no measured AI use. Vertical lines show 95\% intervals from resampling occupations. The bars on the right show what each range of values in 2026 would suggest.}
\label{fig:next}
\end{figure}

\textbf{A test for 2026.} The gap averaged 12 points in 2022--25 (Figure~\ref{fig:next}). Around that level, and around zero before it, past years suggest a typical forecast error of 2 points. So, for the same 294 occupations, the same exposure index and the same 2014--19 base:
\begin{itemize}\setlength{\itemsep}{0pt}
\item \emph{A gap of 16 points or more} would count as evidence that it is still widening. The trend since 2019 points to about 16.5. The slower trend since 2022 points to only about 13, so a gap that keeps widening at that pace would not pass this test.
\item \emph{A gap of 8 points or less} would count as evidence that it is closing.
\item \emph{Anything between} would leave the question open.
\end{itemize}

This is a weak test. If the trend since 2019 continues, the 2026 gap would still fall short of 16 about four times in ten. Resampling occupations gives a larger forecast error, 4.5 points, under which a stable gap would cross 16 almost one time in five, and fall to 8 or below about as often. Neither result would identify the cause: remote work could hold the gap open without AI. BLS had not published the annual occupation-by-age averages for 2026 in the files I use, but the monthly survey records through November are already public. I have not used them here, but the test is not blind: \citet{bhardwaj2026young}, using those records with different age groups and another measure of exposure, already reports a further relative fall for young workers in 2026.

\textbf{The original rule.} The preprint of this paper proposed a slower test, which I keep. Using the 397 matched occupations from 2020 on, ask whether the ratio is lower since 2023 than in 2020--22 where exposure is higher, and whether employment at ages 20--24 has grown more slowly each year since 2021 where exposure is higher. \emph{If both estimates are zero or positive in two consecutive annual updates, that counts against the concern that AI is displacing beginners.} With data through 2025 both are negative: $-0.033$ (standard error 0.012) for the ratio, and $-0.012$ (0.006) a year for employment growth, for each standard deviation of exposure.\footnote{The only change is the December version of the exposure index. With the March version the estimates are $-0.035$ (0.012) and $-0.013$ (0.006). As in the preprint, the ratio estimate weights occupations by employment and the growth estimate does not. With weights, the growth estimate is $-0.009$ (0.004).} The rule has not been triggered.

\section{Conclusion}

Workers in their early twenties have lost ground in the occupations where AI is used most, and I find no comparable loss among the workers just above them. That is visible in public data, outside the technology sector as well as in it. But on the main estimates, at least half of that ground was lost before generative AI was in wide use. The same public tables will show whether the gap keeps widening. They will not show, by themselves, whether AI is the reason.

\section*{Acknowledgements}
\small This is a revised version of a preprint posted on ResearchGate in May 2026 (doi:10.13140/RG.2.2.31316.56966). It corrects the exposure groups used there, extends the data back to 2014, uses the December 2026 exposure index, and adds the comparison by age and the test for 2026. The comparison by age was made after the ratio results were known. The exposure index is produced by Anthropic, the developer of the AI tool described below.

\noindent\textbf{Use of AI.} I used Claude to help write the analysis code, and to help draft and edit this paper. I'm responsible for everything in it, including any mistakes.

\bibliographystyle{plainnat}
\bibliography{references}
\end{document}